\documentclass{aa}

\usepackage{graphicx}
\usepackage{xcolor}
\usepackage{txfonts}
\usepackage{bm}
\bibpunct{(}{)}{;}{a}{}{,}

\usepackage{etoolbox}
\makeatletter
\patchcmd{\aa@manuscriptname}{\jobname}{arxiv}{}{}
\makeatother

\begin{document}

\title{Turbulent gas cloud cores in first star-forming minihalos from high-resolution cosmological zoom-in simulations}
\titlerunning{Turbulent gas cloud cores in first star-forming minihalos}
\authorrunning{K. E. Sadanari and K. Sugimura}

\author{Kenji Eric Sadanari\inst{1,2}\corrauth{kenji.sadanari@ens-lyon.fr}
\and Kazuyuki Sugimura\inst{2}
}

\institute{\'{E}cole Normale Sup\'{e}rieure de Lyon, Centre de Recherche Astrophysique de Lyon, UMR 5574, 69007 Lyon, France
\and Faculty of Science, Hokkaido University, Sapporo, Hokkaido 060-0810, Japan}

\date{}

\abstract
{Understanding the development of turbulence in primordial gas clouds within minihalos is important for first-star formation, as turbulence plays a key role in angular momentum transport and magnetic field amplification.}
{We investigate how turbulence develops in gas clouds within minihalos as they evolve toward runaway collapse and how it influences their dynamical properties, including rotation.}
{We perform cosmological zoom-in simulations of two minihalos with distinct merger histories, varying the number of cells per Jeans length to assess the resolution dependence.}
{In sufficiently resolved simulations, turbulence naturally arises from accretion shocks and develops rapidly following the onset of runaway collapse. Turbulence efficiently transports angular momentum out of the gas cloud core, preventing centrifugal support from significantly slowing its collapse or deforming it into a disk-like structure. In contrast, insufficiently resolved simulations can artificially produce rapidly rotating cores. 
Regardless of the merger history, initially transonic or supersonic turbulence decays toward a subsonic saturation level with a turbulent Mach number of $\mathcal{M}_{\rm turb}\simeq0.2$--$0.3$, as the collapse proceeds on a timescale longer than the free-fall time.
}
{These results suggest that passing through a phase of subsonic turbulence without dynamically significant rotation is a generic feature of primordial gas cloud collapse. Such a turbulent environment provides favorable conditions for rapid magnetic field amplification, which may have significant implications for first-star formation.}


\maketitle
\ifdefined\nolinenumbers\nolinenumbers\fi
\section{Introduction}\label{Sec:introduction}
First stars, or metal-free stars called Population (Pop) III stars, are the first generation of stars formed in the Universe. Theoretically, they are expected to form at redshifts $z\sim20$--$30$, when gas accumulated in dark matter (DM) halos cools and undergoes gravitational collapse. Halos with masses of $\sim10^5$--$10^6\ M_{\odot}$, in which $\rm H_2$ cooling becomes effective, are generally referred to as minihalos \citep[e.g.,][]{Couchman1986,Tegmark1997,Yoshida2003,Greif2015}. Because $\rm H_2$ cooling is less efficient than metal and dust cooling, first-star-forming clouds remain about an order of magnitude warmer than present-day molecular clouds. Consequently, first stars are theoretically predicted to be more massive, with a typical mass of several tens to several hundred solar masses \citep[e.g.,][]{Omukai2003,McKee2008,Hosokawa2016,Hirano2014,Hirano2015}. Such massive stars have the potential to impact the subsequent evolution of the Universe: their ionizing radiation contributes to cosmic reionization \citep[e.g.,][]{Barkana_Loeb2001}, while their supernova explosions enrich the surrounding gas with heavy elements, enabling the formation of the next generation of metal-poor stars \citep[e.g.,][]{Umeda_Nomoto2003,Greif2010,Chiaki2018}. 
 
 The mass and number of first stars formed within a minihalo are broadly determined by the initial properties of the host minihalo and the collapsing gas cloud. For example, combining cosmological simulations with radiation-hydrodynamic calculations, \citet{Hirano2014,Hirano2015} showed that the final stellar mass correlates with the mass and rotational strength of the collapsing gas cloud and, in particular, with the gas infall rate at the cloud scale. In addition, the angular momentum of the gas cloud affects the tendency for disk fragmentation, which is a key process for producing binary or multiple systems
  \citep[e.g.,][]{Stacy2010,Smith2011,Greif2012,Susa2019,Sugimura2020,Wollenberg2020,Kimura2021}, and how much Pop III binaries widen due to gas accretion \citep[e.g.,][]{Chon2019,Sugimura2023,Park2024}.
 
 Turbulence is one of the key properties of gas clouds that influence the formation of the first stars. Gas accretion onto DM halos can naturally generate turbulence through baroclinic vorticity generation, as confirmed by cosmological simulations \citep[e.g.,][]{Wise_Abel2007,Greif2008}. Its strength can be further enhanced by DM halo mergers \citep[e.g.,][]{Prieto2012} and by the relative streaming motion between baryons and DM \citep[e.g.,][]{Greif2011a,Chen.A2025}. If the turbulence becomes supersonic, it can promote fragmentation of the gas cloud \citep[e.g.,][]{Chen.K2025}. Turbulent motions can also drive angular momentum transport by redistributing gas with different specific angular momenta \citep[e.g.,][]{Greif2012}.

 Once a turbulent cascade is fully developed, it can drive a small-scale dynamo \citep[e.g.,][]{Kazantsev1968,Subramanian1998,Subramanian1999,Brandenburg2005}, which is expected to rapidly amplify magnetic fields to the equipartition level during the collapse 
 \citep[e.g.,][]{Schleicher2010,Schober2012,Xu_Lazarian2016,McKee2020,Higashi2024}. 
 Several magnetohydrodynamic (MHD) simulations have suggested that such amplified magnetic fields can in turn affect first-star formation through stabilization by magnetic pressure, angular-momentum transport by magnetic tension, and the launching of outflows \citep[e.g.,][]{Sharda2020,Sharda2021,Stacy2022,Sadanari2023,Sadanari2024}.

Despite its importance, our understanding of turbulence within minihalos remains limited. A major difficulty is the high computational cost of resolving the broad range of scales from the halo scale down to the viscous dissipation scale, where the turbulent cascade terminates. As a result, the evolution of turbulence can be sensitive to the spatial resolution of numerical simulations. In simulations of self-gravitating gas, the resolution is typically controlled by the Jeans number $N_{\rm J}$, defined as the number of cells per local Jeans length. \citet{Higashi2021} suggested that at least $N_{\rm J}=128$ is required to capture turbulent amplification during gravitational collapse. 
 
 In this study, we investigate the emergence and development of turbulence in minihalos and its effects on the properties of collapsing gas clouds. To achieve the high spatial resolution required to capture turbulent motions, we perform cosmological zoom-in simulations centered on a target minihalo. We also carry out simulations with different Jeans resolutions, ranging from $N_{\rm J}=16$ to $512$. Although this resolution is still insufficient to resolve the turbulent dissipation scale, comparing simulations at different resolutions allows us to examine how resolving smaller-scale turbulent motions affects the global properties of the gas cloud. This comparison also enables us to assess the robustness of our results and the importance of turbulence in the first-star-forming environment.

This paper is organized as follows. Sect.~\ref{sec_method} describes the numerical setup and methods. In Sect.~\ref{sec3.1}, we examine the evolution of a gas cloud in a weak-merger minihalo and the development of turbulence during runaway collapse. In Sect.~\ref{sec3.2}, we investigate the dependence of the cloud properties and turbulent motions on numerical resolution. In Sect.~\ref{sec3.3}, we examine the effects of subclump mergers by comparing the weak-merger and strong-merger minihalos. Finally, Sect.~\ref{secSum} summarizes our main findings and discusses their implications for first-star formation.
\section{Numerical method}\label{sec_method}
\subsection{Code description}
We perform cosmological simulations using the adaptive mesh refinement (AMR) code RAMSES \citep{Teyssier2002}. For the hydrodynamics, we adopt the HLLC Riemann solver with the MinMod slope limiter. Since we focus on the epoch before metal enrichment by star formation, we solve a non-equilibrium primordial chemical network consisting of $\rm H,\ H^+,\ H_2,\ He,\ He^+,$ and $\rm He^{2+}$. The abundance of $\rm H^-$, which serves as a key intermediate species in $\rm H_2$ formation, is calculated assuming chemical equilibrium with the other species. 
We follow the thermal evolution of the gas by including the relevant heating and cooling processes for primordial gas, such as $\rm H_{\rm 2}$ cooling, HI Ly$\alpha$ cooling, and chemical heating and cooling. We use modified versions of the chemistry and cooling modules of RAMSES-RT \citep{Rosdahl2013}, based on \citet{Park2021}.

We employ two refinement criteria throughout the simulations. One is a Lagrangian refinement criterion, under which a cell is refined when it contains more than eight DM particles or when the gas mass within the cell exceeds eight times the initial mean gas mass per cell. The other is the Jeans refinement criterion, in which a cell is further refined whenever its size $\Delta x$ fails to resolve the local Jeans length $L_{\rm J}$ by at least $N_{\rm J}$ cells, i.e., $\Delta x > L_{\rm J}/N_{\rm J}$. This criterion is commonly adopted in simulations of self-gravitating systems to resolve gravitational collapse. The Jeans number $N_{\rm J}$ also controls the range of turbulent scales that can be resolved.
\begin{figure*}
\centering
\includegraphics[trim=350 250 0 180, width=\linewidth, height=0.75\textheight, keepaspectratio, clip]{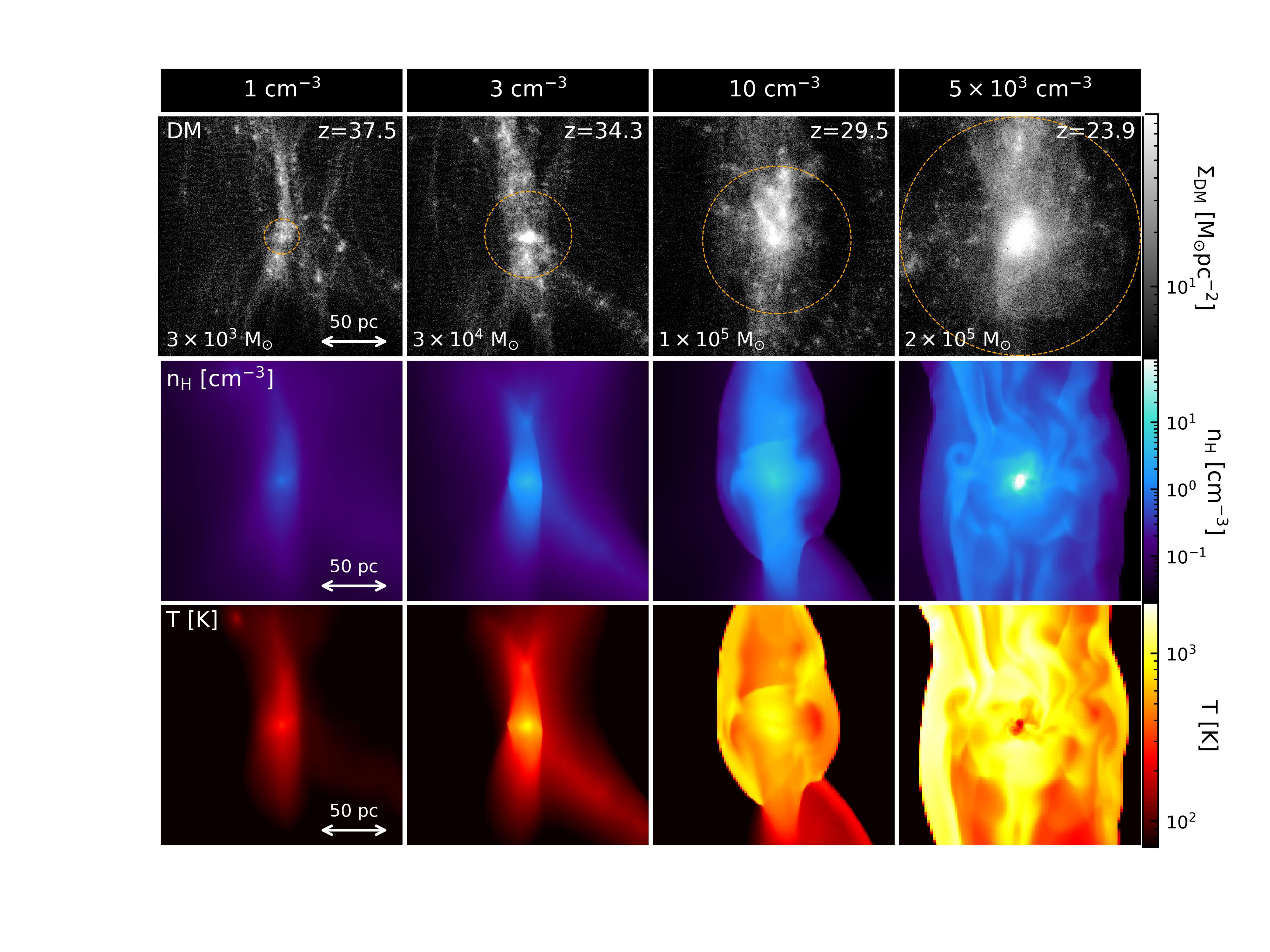}  
\caption{
2D maps of the DM surface density (top) and slices of the gas number density (middle) and temperature (bottom) at four different maximum gas number densities, $n_{\rm H,max}=1,\ 3,\ 10,$ and $5\times 10^{3}\ \rm cm^{-3}$, for the weak-merger case in the $N_{\rm J}=256$ run. The DM surface density is integrated over the width of each panel.  The numbers in the upper-right corners of the DM panels indicate the redshifts. Orange circles mark the virial radius of the target minihalo, whose DM mass is given in the lower-left corner of each DM panel.
}
\label{fig3.1}
\end{figure*}
\subsection{Initial conditions}
We perform cosmological zoom-in simulations which start at $z=100$ in a cosmological box with a side length of $1~h^{-1}\ {\rm cMpc}$. The initial cosmological perturbations are generated by MUSIC \citep{Hahn_Abel2011}, assuming a $\Lambda$CDM cosmology with $\Omega_{\rm m}=0.31$, $\Omega_{\Lambda}=0.69$, $\Omega_{\rm b}=0.048$, and $H_0=68~{\rm km~s^{-1}\ Mpc^{-1}}$. We do not include the baryon--DM streaming motion, which can enhance turbulence inside minihalos.

To efficiently achieve high spatial resolution in gas clouds, we perform zoom-in simulations around a target minihalo. In order to identify the target minihalo and obtain the information needed to define the zoom-in regions, we first carry out two preliminary cosmological simulations, as described below. 

In the first step, we perform a DM-only cosmological simulation to identify the regions where minihalos exist. The simulation uses $256^3$ DM particles with a mass of $m_{\rm DM}=6.6\times10^3~M_\odot$ at refinement level $\ell=8$. From this simulation, we search for the most massive DM halo at $z=10$ using \textsc{ROCKSTAR} \citep{Behroozi2013}. This halo has a mass of $1.7\times10^{8}~M_\odot$, and its position is adopted as the center of the zoom-in region for the next step.

Next, we rerun the simulation including hydrodynamics, with a zoom-in region around the most massive halo identified in the first run. By including hydrodynamics, we can determine the position and size of a minihalo when its gas cloud is undergoing collapse. The initial zoom-in region is identified by tracing back the DM particles belonging to the halo to the redshift $z=100$. We then increase the refinement level from $\ell=6$ to $\ell=11$, with the highest-resolution region having a width of $0.125~h^{-1}\ {\rm cMpc}$. The lowest-mass DM particles with $m_{\rm DM,min}=13~M_\odot$ are placed in this region. We adopt a Jeans resolution of $N_{\rm J}=16$. In this simulation, several minihalos form within the zoom-in region. Among them, we select two target minihalos with contrasting merger histories: one is a ``strong-merger minihalo'' whose gas dynamics are significantly disturbed by a merger with a relatively massive DM subclump, and the other is a ``weak-merger minihalo'' whose gas dynamics are only weakly affected by mergers. We record the position and virial radius $r_{\rm vir}$ of each target minihalo when the maximum gas number density reaches $10^6\ \rm cm^{-3}$.
The strong- and weak-merger minihalos have masses of $4.0\times10^5~M_\odot$ ($z=26.2$) and $2.4\times10^5~M_\odot$ ($z=23.4$), respectively.

Finally, we perform the simulation with a smaller zoom-in region around each target minihalo. To do so, we again trace back the DM particles located within $1.5r_{\rm vir}$ of each minihalo to $z=100$ and define each zoom-in region as the smallest rectangular box enclosing their initial positions. By restricting the zoom-in regions in this way, we can increase the zoom-in refinement level to $\ell=13$ with $m_{\rm DM,min}=0.2~M_\odot$, while keeping the computational cost manageable. We then rerun the cosmological simulations with different Jeans resolutions of $N_{\rm J}=16$, $64$, $256$, and $512$ to investigate the evolution of turbulence in the gas clouds. Jeans refinement is applied only to gas with $n_{\rm H}>0.1~{\rm cm^{-3}}$ within $1.5r_{\rm vir}$ of the minihalo.
\section{Results}\label{sec3}
We present the evolution of primordial gas clouds from the formation of minihalos to the stage of runaway collapse due to gas self-gravity. We first focus on gas cloud evolution in a weak-merger minihalo, where mergers between DM subclumps have a relatively weak impact on the gas dynamics (Sects.~\ref{sec3.1} and \ref{sec3.2}). We then compare this case with a strong-merger minihalo, where merger-driven disturbances are more prominent (Sect.~\ref{sec3.3}).
\begin{figure}
\centering
\includegraphics[trim=0 0 40 0, width=\linewidth, height=0.75\textheight, keepaspectratio, clip]{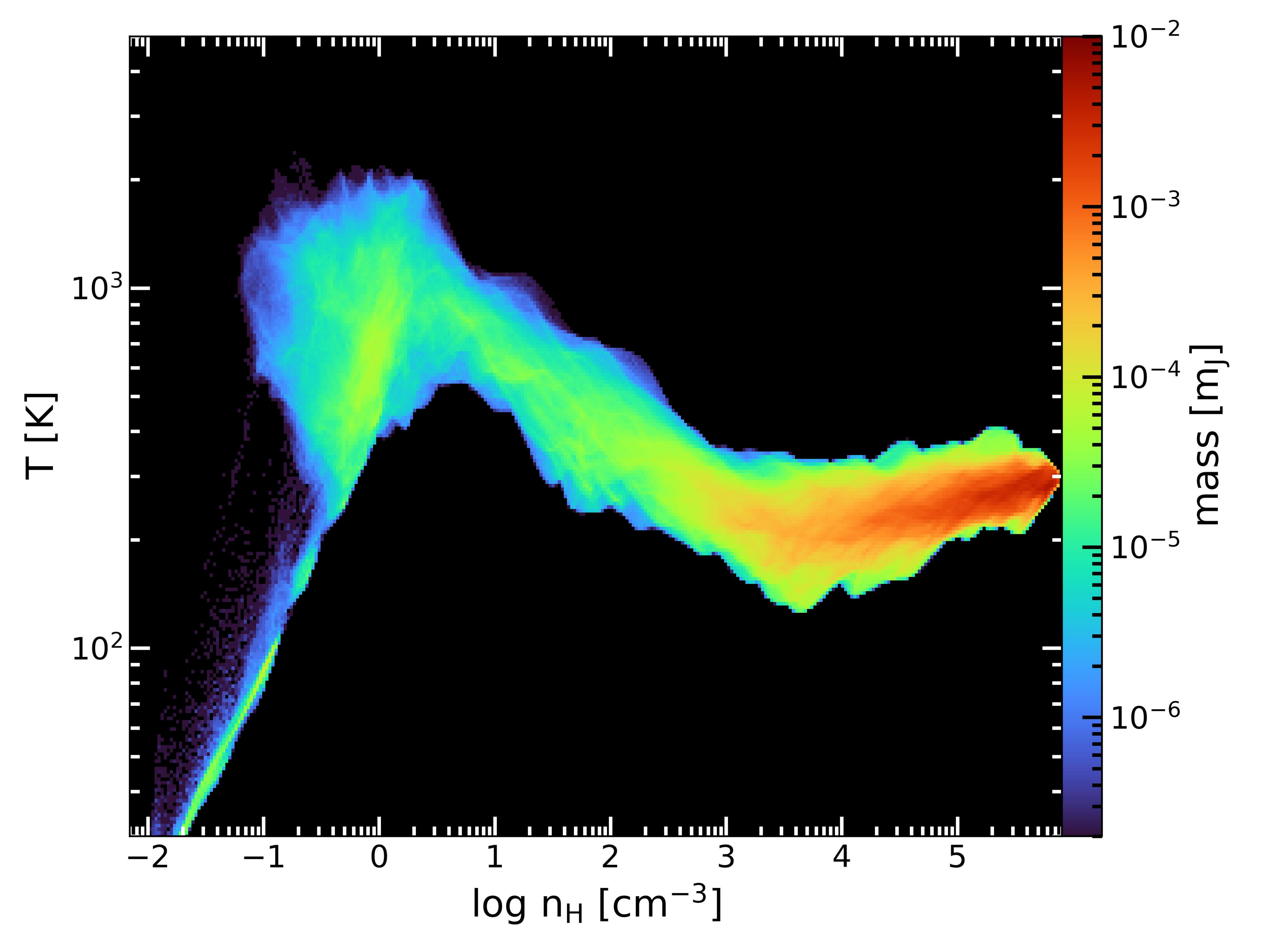}  
\caption{
Density--temperature distribution at the end of the simulation with $N_{\rm J}=256$. The color indicates the gas mass in each density-temperature bin in units of the Jeans mass $m_{\rm J}=(\pi/6)\rho L_{\rm J}^{3}$.
}
\label{fig3.2}
\end{figure}
\begin{figure}
\centering
\includegraphics[trim=0 0 0 0, width=\linewidth, height=0.7\textheight, keepaspectratio, clip]{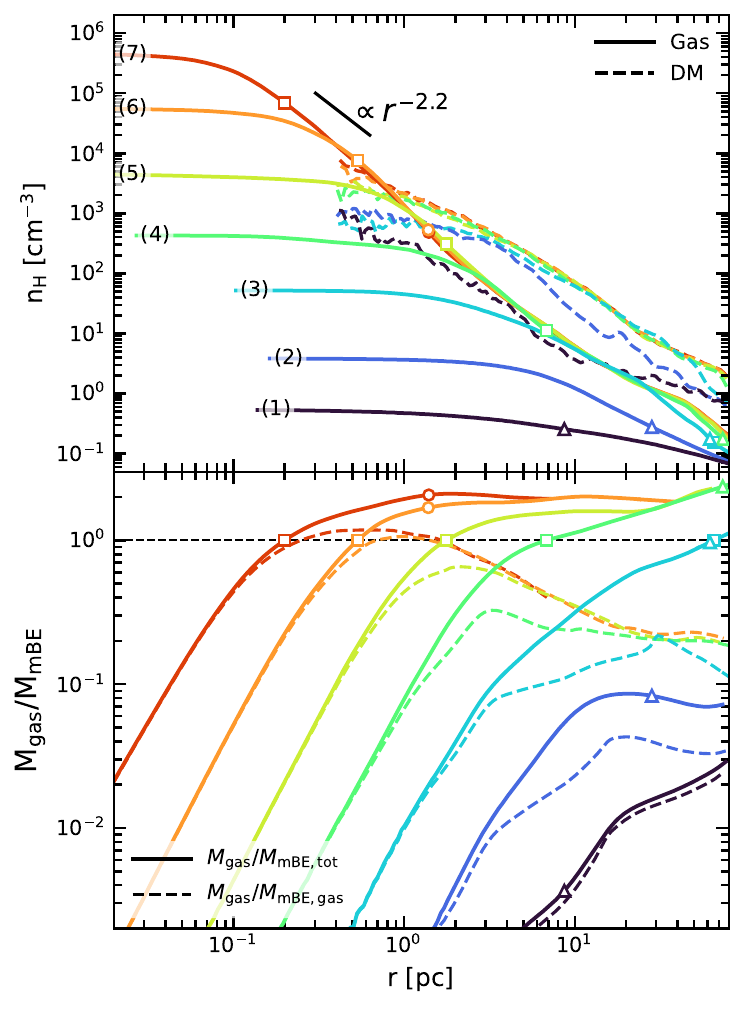}  
\caption{
Top: Radial number density profiles of the gas (solid) and DM (dashed). Labels (1)-(7) indicate epochs with maximum gas densities $n_{\rm H,max}=$ 
(1) $0.5$, (2) $5$, (3) $50$, (4) $500$, (5) $5\times10^{3}$, (6) $5\times10^{4}$, and (7) $5\times10^{5}\ \rm cm^{-3}$, respectively. The corresponding elapsed times from epoch (1) are $0$, $15$, $50$, $65.5$, $71.3$, $74.2$, and $75~{\rm Myr}$.
Bottom: radial profiles of $\kappa_{\rm mBE,tot}\equiv M_{\rm gas}/M_{\rm mBE,tot}$ (solid), where $M_{\rm mBE,tot}$ is the modified Bonnor--Ebert mass including DM gravity, and $\kappa_{\rm mBE,gas}\equiv M_{\rm gas}/M_{\rm mBE,gas}$ (dashed), following \citet{Gurian2025}. The triangles mark the virial radius, the squares mark the inner-core radius defined by $\kappa_{\rm mBE,tot}=1$, and the circles mark the radius defined by $M_{\rm gas}=M_{\rm DM}$.
}
\label{fig3.3}
\end{figure}
\begin{figure*}
\centering
\includegraphics[trim=350 250 0 180, width=\linewidth, height=0.75\textheight, keepaspectratio, clip]{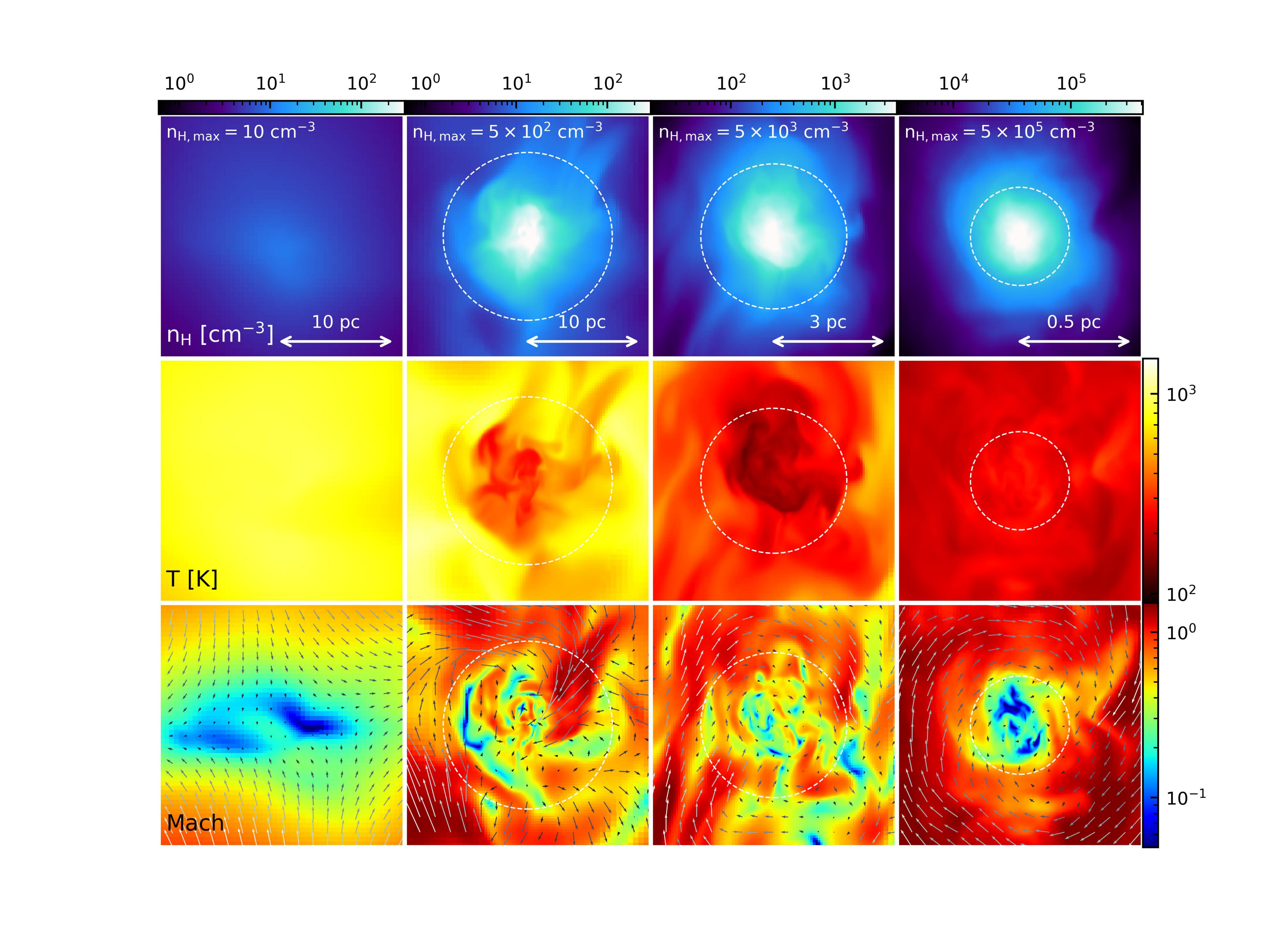}  
\caption{
Slices of the gas number density (top), temperature (middle), and Mach number (bottom) at four different maximum densities $n_{\rm H,max}$, zoomed in on the inner-core scale. The white circles indicate the inner-core radius. Vectors in the bottom panels represent the velocity field, with colors indicating the velocity magnitude (increasing from black to white).
}
\label{fig3.4}
\end{figure*}
\subsection{Weak merger minihalo}\label{sec3.1}
\subsubsection{Overall evolution}\label{sec3.1.1}
First stars form in gravitationally unstable gas clouds within a minihalo. We begin by briefly describing how such clouds develop within a weak-merger minihalo. Fig.~\ref{fig3.1} shows the DM surface density distribution (top row), together with slices of the hydrogen number density $n_{\rm H}$ (middle row) and gas temperature (bottom row) in the simulation with $N_{\rm J}=256$. The four columns correspond to the epochs at which the maximum gas density reaches $n_{\rm H,max}=1$, $3$, $10$, and $5\times10^{3}\ {\rm cm^{-3}}$, respectively. The orange circles in the DM panels indicate the virial radius identified by \textsc{ROCKSTAR}, while the enclosed DM mass is shown in the lower-left corner of each panel.

The panels from $n_{\rm H,max}=1$ to $3\ {\rm cm^{-3}}$ show the stage during which the target minihalo grows hierarchically through asymmetric accretion along filamentary structures and mergers with smaller DM clumps. As a result, the halo mass increases, accompanied by an expansion of the virial radius, as indicated by the orange circles. 
If relatively massive DM subclumps fall into the minihalo, the halo mass can increase rapidly, potentially having a significant impact on the gas dynamics. We discuss these merger effects in Sect.~\ref{sec3.3}.

As the minihalo grows, gas also falls into its gravitational potential well. The accumulated gas is adiabatically compressed as the potential well deepens, up to the stage shown in the panels at $n_{\rm H,max}=10\ {\rm cm^{-3}}$. This adiabatic heating promotes the formation of molecular hydrogen. Once the gas temperature reaches $\sim 10^3\ {\rm K}$ (the third column), sufficient $\rm H_2$ has formed for the cooling timescale $t_{\rm cool}$ to become comparable to the free-fall timescale $t_{\rm ff}$, allowing the gas to cool efficiently. As a result, the gas begins to collapse as it loses thermal pressure support, on a timescale of $t_{\rm col}\sim t_{\rm cool}\sim t_{\rm ff}$. During this collapse, the gas cools to several hundred K, as shown in the rightmost column.

As the gas density increases to $n_{\rm H}\sim10^{3}$--$10^{4}\ {\rm cm^{-3}}$, the rotational levels of $\rm H_2$ approach local thermodynamic equilibrium, reducing the efficiency of $\rm H_2$ cooling relative to compressional heating. This leads to an increase in the gas temperature, as shown in Fig.~\ref{fig3.2}, which presents the density--temperature distribution at the end of the simulation with $N_{\rm J}=256$. From this figure, we can see that the gas temperature begins to rise again at around $5\times10^{3}\ {\rm cm^{-3}}$. This turning point is known as the loitering point \citep[e.g.,][]{Bromm1999}.

Even after passing the loitering point, the gas cloud continues to undergo runaway collapse despite the increase in gas temperature. This is because the effective adiabatic index, $\gamma_{\rm eff}\equiv d\ln P/d\ln\rho\simeq1.1$, remains below the critical value of $4/3$ for stability against spherical gravitational collapse. By this stage, the collapse is driven primarily by gas self-gravity rather than DM gravity. In the next section, we examine in more detail how the physical mechanisms governing the contraction of the gas cloud change during its evolution.
\subsubsection{Driving mechanism of the gas collapse}\label{sec3.1.2}
As the minihalo grows and gas accumulates within it, the driving mechanism of the gas contraction changes. To clarify this change, we plot the radial profiles of the gas number density (solid lines) and DM density (dashed lines) in the upper panel of Fig.~\ref{fig3.3}. In addition, we plot the radial profiles of the stability parameter $\kappa_{\rm mBE}(r) \equiv M_{\rm gas}(<r)/M_{\rm mBE}(r)$ in the lower panel to assess whether the enclosed gas mass $M_{\rm gas}$ can remain gravitationally stable. $M_{\rm mBE}(r)$ is the modified critical Bonnor--Ebert (BE) mass introduced by \citet{Gurian2025}. It represents the maximum gas mass that can remain gravitationally stable under the actual non-isothermal equation of state. Thus, when the ratio $\kappa_{\rm mBE}$ is below unity, the gas enclosed within $r$ can, in principle, be supported by thermal pressure against gravity. This condition roughly corresponds to the regime where the sound-crossing time $t_{\rm cross}\simeq r/c_{\rm s}$ is shorter than the free-fall time $t_{\rm ff}$
\footnote{
Neglecting DM gravity, we can estimate the modified BE mass by balancing the pressure gradient against gravity, i.e., $c_{\rm s}^2/r \sim GM_{\rm mBE}/r^2$, which gives $M_{\rm mBE}\sim c_{\rm s}^2r/G$. Using $M_{\rm gas}\sim \rho_{\rm gas}r^3$, we obtain $\kappa_{\rm mBE}\equiv M_{\rm gas}/M_{\rm mBE}\sim G\rho_{\rm gas}r^2/c_{\rm s}^2\sim(t_{\rm cross}/t_{\rm ff})^2$.
}. The solid and dashed lines in the lower panel represent $\kappa_{\rm mBE,tot}\equiv M_{\rm gas}/M_{\rm mBE,tot}$ for combined gas and DM gravity and $\kappa_{\rm mBE,gas}\equiv M_{\rm gas}/M_{\rm mBE,gas}$ for gas gravity alone, respectively.

We divide the gas-cloud collapse into four stages according to the physical mechanisms driving the contraction. The first stage is adiabatic compression driven by the growth of the DM halo, corresponding to the evolution from lines (1) to (2) in Fig.~\ref{fig3.3} ($n_{\rm H,max}<10\ {\rm cm^{-3}}$). Because $M_{\rm gas}\ll M_{\rm DM}$, the gas dynamics are dominated by the gravitational potential of the DM halo. As the halo grows, the deepening potential well compresses the gas, increasing the gas density throughout the region within the virial radius (indicated by triangles). At this stage, the gas mass within the halo is small and remains well below the critical mass $M_{\rm mBE,tot}$. Therefore, the gas can evolve while maintaining a gravitationally stable structure close to hydrostatic equilibrium, unless disturbed by sudden accretion events, such as mergers with DM subclumps.

The second stage is global contraction driven by cooling ($10\ {\rm cm^{-3}}<n_{\rm H,max}<50\ {\rm cm^{-3}}$), corresponding to the evolution from lines (2) to (3). Once the maximum gas density reaches $n_{\rm H,max}\sim 10\ {\rm cm^{-3}}$, the $\rm H_{\rm 2}$ cooling timescale becomes comparable to the free-fall timescale $t_{\rm ff}$, and the gas temperature begins to decrease (see Fig.~\ref{fig3.2} or Fig.~\ref{fig3.8}(b)). As a result, the gas begins to contract due to the loss of thermal energy. However, $\kappa_{\rm mBE,tot}$ remains below unity throughout the region within the virial radius (indicated by triangles) up to the stage represented by solid line (3) in the lower panel. This suggests that sound waves can communicate structural changes throughout the cloud, allowing it to contract globally. Consequently, the gas density increases throughout the cloud, as seen from lines (2) to (3) in the upper panel. In other words, the inner core and outer envelope still evolve together, unlike in the subsequent runaway-collapse stage.

The third stage is a cooling-driven runaway collapse in a DM-dominated gravitational potential, corresponding to the evolution from lines (3) to (5) ($50~{\rm cm^{-3}}<n_{\rm H,max}<5\times10^{3}~{\rm cm^{-3}}$). From this stage onward, a radius at which $\kappa_{\rm mBE,tot}=1$ appears within the halo, as indicated by the squares in Fig.~\ref{fig3.3}. This radius can be interpreted as the inner-core radius $r_{\rm core}$. The inner core contracts on a timescale comparable to the free-fall timescale $t_{\rm ff}\propto\rho^{-1/2}$, leaving behind the lower-density envelope.

In the fourth stage ($n_{\rm H,max}>5\times10^{3}\ {\rm cm^{-3}}$), the gas cloud begins to undergo runaway collapse driven by its own self-gravity rather than DM gravity (lines 5 to 7). We can see this transition from the fact that the gas density (solid lines) exceeds the DM density (dashed lines) within the central sub-parsec region. The circles mark the radii where the enclosed gas and DM masses become comparable ($M_{\rm gas}\simeq M_{\rm DM}$). Once the cloud enters this runaway-collapse stage, the envelope density profile approaches $\rho_{\rm env}\propto r^{-2.2}$ (black solid line in the upper panel), as expected for the self-similar collapse of a polytropic gas with $\gamma_{\rm eff}\simeq1.1$ \citep{Larson1969, Yahil1983, Omukai_Nishi1998}.
\begin{figure}
\centering
\includegraphics[trim=0 0 0 0, width=\linewidth, height=0.75\textheight, keepaspectratio, clip]{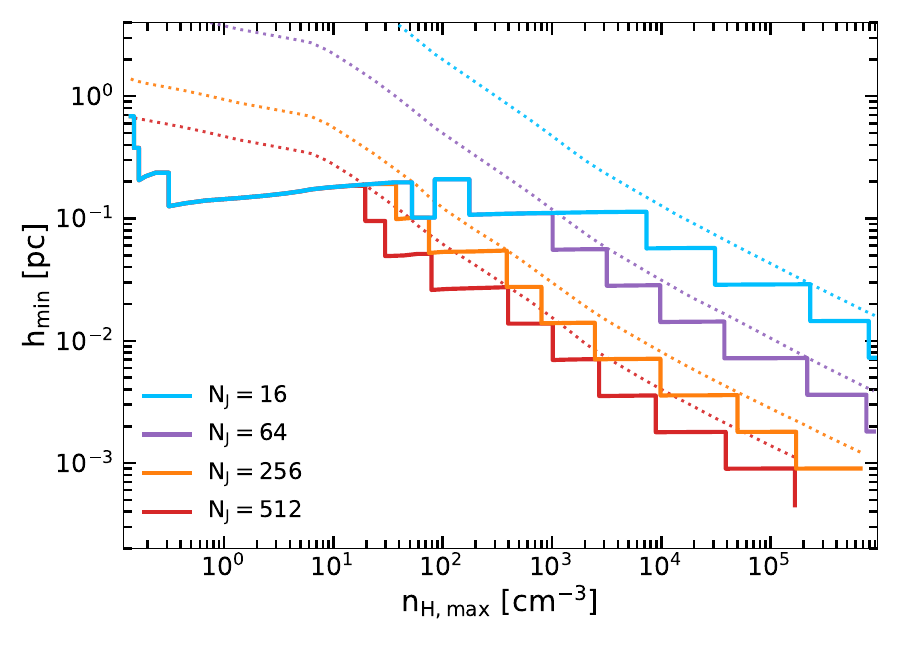}  
\caption{
Time evolution of the minimum cell size for runs with different Jeans resolutions: $N_{\rm J}=16$ (blue), $64$ (purple), $256$ (orange), and $512$ (red). The dotted lines indicate the critical cell sizes $h_{\rm cr}=L_{\rm J}/N_{\rm J}$ for Jeans refinement in each run, where $L_{\rm J}$ is calculated from the central gas density and temperature. Jeans refinement becomes active when the minimum cell size (solid lines) reaches the corresponding critical value (dotted lines).
}
\label{fig3.5}
\end{figure}
\begin{figure*}
\centering
\includegraphics[trim=400 300 0 250, width=\linewidth, height=0.75\textheight, keepaspectratio, clip]{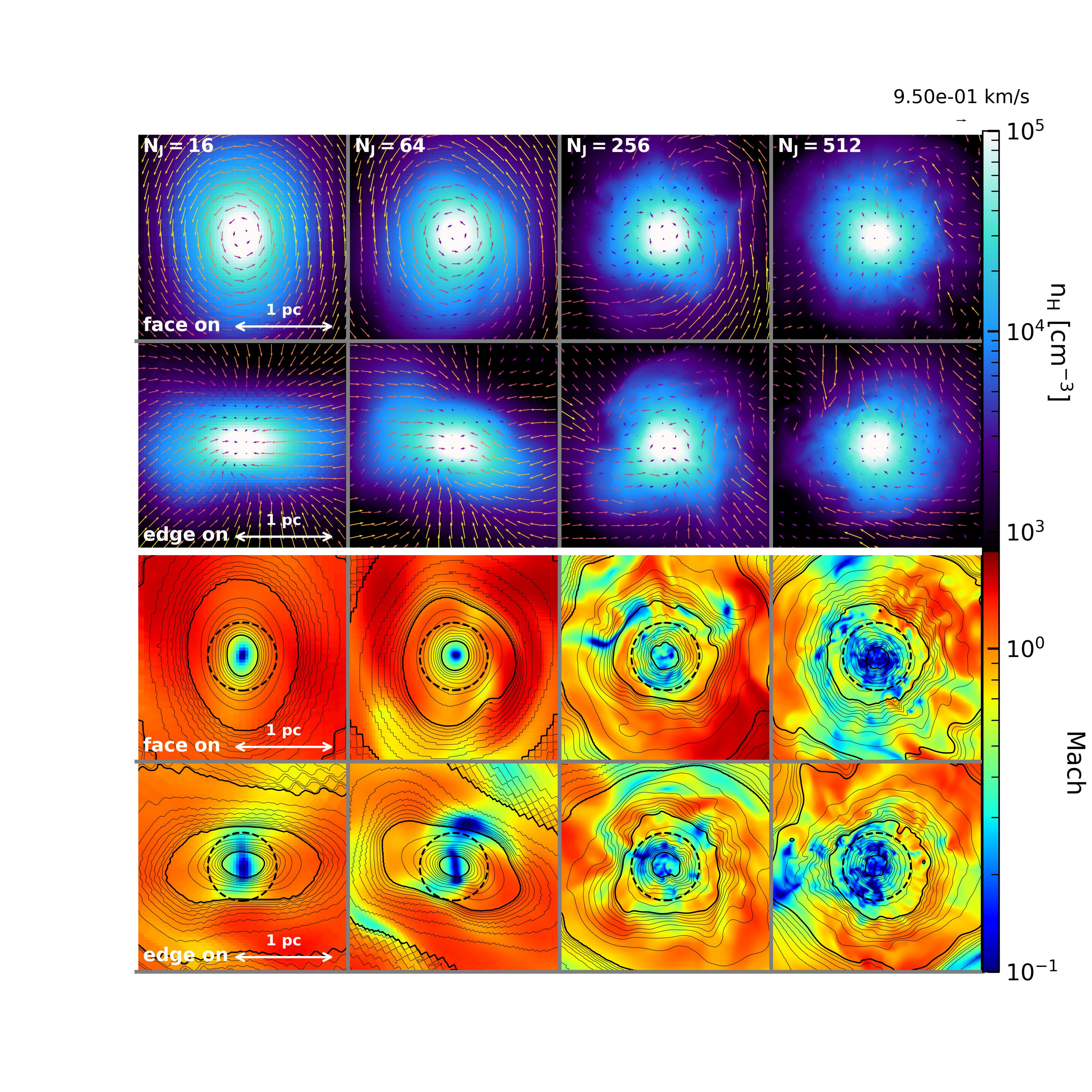}  
\caption{
Slices of gas density and Mach number for simulations with Jeans number $N_{\rm J}=16,\ 64,\ 256,$ and $512$.  The top and second rows show face-on and edge-on density slices, respectively, at a central density of  $n_{\rm H,max}=1.5\times10^5\ \rm cm^{-3}$. Arrows indicate the velocity vectors projected onto each plane, where both the color and length represent the velocity magnitude. The third and fourth rows show the corresponding face-on and edge-on slices of the Mach number, respectively, with iso-density contours (black lines). The black dashed circles on the Mach number slices mark the inner core radius $r_{\rm core}$.
}
\label{fig3.6}
\end{figure*}
\subsubsection{Development of turbulence in the gas cloud}\label{sec3.1.3}
Fig.~\ref{fig3.4} shows slices of the gas number density (top), temperature (middle), and Mach number (bottom) at four different maximum densities, zoomed in on the inner-core scale. The white circles indicate the inner-core radius $r_{\rm core}$, as defined in Sect.~\ref{sec3.1.2}. Since the inner core has its own bulk translational motion relative to the simulation box, we show the Mach numbers and velocity vectors after subtracting the mass-weighted mean gas velocity within $r_{\rm core}$. Hereafter, all velocity fields are shown in the rest frame of the inner core.

The leftmost column shows the stage when the gas has been heated to the virial temperature of $\sim10^3\ {\rm K}$. At this stage, only large-scale coherent motions exist, as can be seen from the velocity vectors in the bottom panel. After the onset of runaway collapse driven by $\mathrm{H}_2$ cooling, randomly oriented motions gradually develop within the inner core, as shown by the Mach number panel in the second column. From this stage to the rightmost column at $n_{\rm H,max}=5\times10^5\ {\rm cm^{-3}}$, the Mach number within the inner core continues to decrease, indicating that the turbulence decays to subsonic levels. This decay is attributed to the contraction proceeding more slowly than the free-fall timescale, as discussed in Sect.~\ref{sec3.2}. Nevertheless, the turbulence has a significant impact on the morphology and rotational strength of the gas cloud by driving angular momentum transport. In the next section, we show the importance of resolving this turbulence for accurately capturing the properties of the collapsing cloud by comparing simulations with different resolutions.
\subsection{Resolution dependence}\label{sec3.2}
\begin{figure*}
\centering
\includegraphics[trim=0 0 0 0, width=\linewidth, height=0.7\textheight, keepaspectratio, clip]{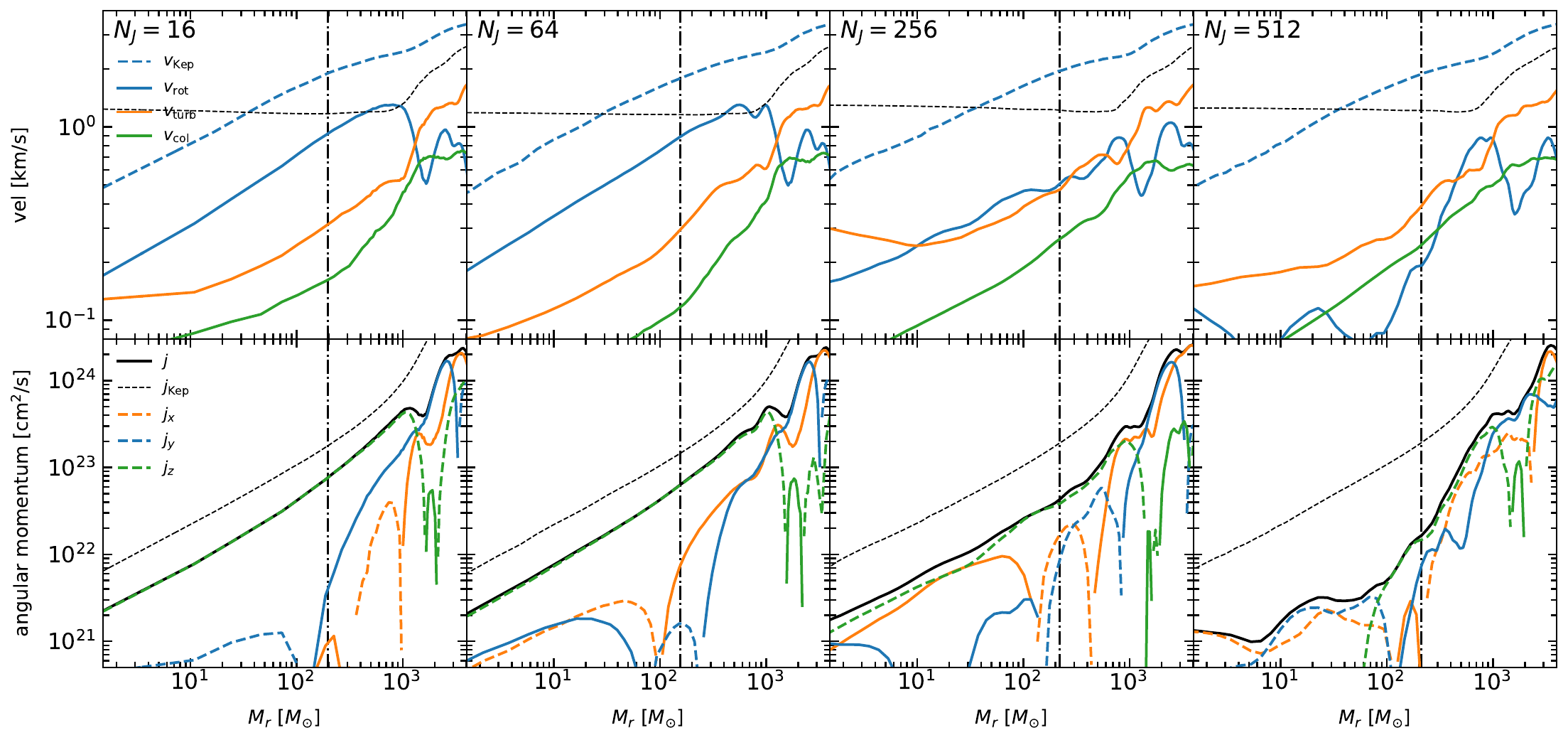}  
\caption{
Velocity and specific angular momentum profiles of the gas cloud core at the same epoch as Fig.~\ref{fig3.6} ($n_{\rm H,max}=1.5\times10^{5}\ {\rm cm^{-3}}$) for the four resolution runs with $N_{\rm J}=16$, $64$, $256$, and $512$.
Top row: enclosed-mass profiles of the rotational velocity $v_{\rm rot}$ (blue), collapse velocity $v_{\rm col}$ (green), and turbulent velocity $v_{\rm turb}$ (orange). The vertical dash-dotted lines denote the inner-core radius $r_{\rm core}$, and the nearly horizontal dashed lines indicate the sound speed. 
Bottom row: specific angular momentum profiles. The orange, blue, and green lines show the $x$-, $y$-, and $z$-components of the specific angular momentum, respectively, measured in a coordinate system where the $z$-axis is aligned with the total angular momentum vector of the gas cloud core. Dashed and solid lines denote positive and negative values, respectively. The black solid lines show the magnitude, $j=(j_x^2+j_y^2+j_z^2)^{1/2}$, while the black dashed lines indicate the Keplerian specific angular momentum, $j_{\rm Kep}=[G(M_{\rm gas}+M_{\rm DM})r]^{1/2}$.
}
\label{fig3.7}
\end{figure*}
In this section, we examine how the turbulence developing within the gas cloud core affects the global properties of the cloud. Although fully resolving turbulent motions down to the dissipation scale is computationally expensive, such resolution may not be necessary to capture the effects of turbulence on global cloud properties. Since turbulent kinetic energy is generally concentrated on large scales, these effects are expected to converge once large-scale turbulent motions are sufficiently resolved.

To examine this resolution dependence, we compare four simulations with different Jeans numbers, $N_{\rm J}=16,\ 64,\ 256,$ and $512$. Fig.~\ref{fig3.5} shows the evolution of the minimum cell size $h_{\rm min}$ as a function of $n_{\rm H,max}$. The dotted lines indicate the critical cell sizes $h_{\rm cr}=L_{\rm J}/N_{\rm J}$ for Jeans refinement in each run. The Jeans length $L_{\rm J}$ is calculated using the central gas density and temperature. Until $n_{\rm H,max}\simeq10\ {\rm cm^{-3}}$, only Lagrangian refinement driven by DM mass assembly operates, and $h_{\rm min}$ (solid lines) follows a nearly identical evolutionary track in all four runs. At higher densities, $h_{\rm min}$ reaches the critical cell size (dotted lines), triggering Jeans refinement to prevent it from exceeding the critical value. Jeans refinement begins at lower densities for larger $N_{\rm J}$, ranging from $n_{\rm H,max}\simeq10\ {\rm cm^{-3}}$ for $N_{\rm J}=512$ to $\simeq7\times10^3\ {\rm cm^{-3}}$ for $N_{\rm J}=16$.

Fig.~\ref{fig3.6} shows 2D slices of density (first and second rows) and Mach number (third and fourth rows) at $n_{\rm H,max}=1.5\times10^{5}\ {\rm cm^{-3}}$ for the four resolution runs. Face-on and edge-on views are shown with respect to the angular momentum axis of the inner core $r_{\rm core}$ (black dashed circles in the Mach number panels). The density panels include velocity vectors, while the black solid lines in the Mach number panels indicate density contours.

We can clearly see a resolution dependence in both the density and velocity structures. In the lower-resolution runs with $N_{\rm J}\leq 64$, the gas cloud core develops a disk-like morphology and exhibits coherent rotation around a well-defined rotation axis. In contrast, the higher-resolution runs with $N_{\rm J}\geq 256$ produce more spherical cloud cores, with highly turbulent velocity fields and no well-defined rotation axis. These features indicate that turbulence dominates over ordered rotation in the high-resolution runs, resulting in weaker centrifugal support.

To examine the relation between turbulence and rotation, we decompose the total velocity field $\bm{v}$ into the collapsing, rotational, and turbulent components. We first construct one-dimensional radial profiles of the mean radial and tangential velocities by averaging over spherical shells. We then linearly interpolate these profiles to the radius of each cell to reconstruct the three-dimensional mean collapse and rotational velocity fields, $\bm{v}_{\rm col}$ and $\bm{v}_{\rm rot}$, respectively. Finally, we obtain the turbulent velocity field by subtracting these two components from the original velocity field, $\bm{v}_{\rm turb}=\bm{v}-\bm{v}_{\rm col}-\bm{v}_{\rm rot}$. The top row of Fig.~\ref{fig3.7} shows $|\bm{v}_{\rm rot}|$ (blue), $|\bm{v}_{\rm col}|$ (green), and $|\bm{v}_{\rm turb}|$ (orange) as functions of enclosed gas mass at the same epoch as in Fig.~\ref{fig3.6}. For comparison, we also plot the Keplerian velocity $v_{\rm Kep}$ calculated from the enclosed gas and DM masses (blue dashed line) and the sound speed $c_{\rm s}$ (black dashed line). The vertical dash-dotted lines indicate $r_{\rm core}$. 

In the lower-resolution runs ($N_{\rm J}\leq 64$), the central core ($r<r_{\rm core}$) rotates nearly as a rigid body at approximately half the Keplerian velocity, i.e., $v_{\rm rot}/v_{\rm Kep}\sim 0.5$. This indicates that the core reaches the self-regulated upper limit of rotational support in a disk-like configuration \citep[e.g.,][]{Matsumoto1997,Machida2005}. As the resolution increases, however, the rotational velocity systematically decreases, and turbulent motions become dominant in the higher-resolution runs ($N_{\rm J}\geq 256$). Note that the turbulent component in the lower-resolution runs ($N_{\rm J}=16$ and $64$) does not represent isotropic turbulence as in the higher-resolution runs. Instead, it mainly reflects the difference between the elliptical orbits seen in the face-on views of Fig.~\ref{fig3.6} and the circular orbits implied by the spherical averaging procedure.
\begin{figure*}
\centering
\includegraphics[trim=0 0 0 0, width=\linewidth, height=0.7\textheight, keepaspectratio, clip]{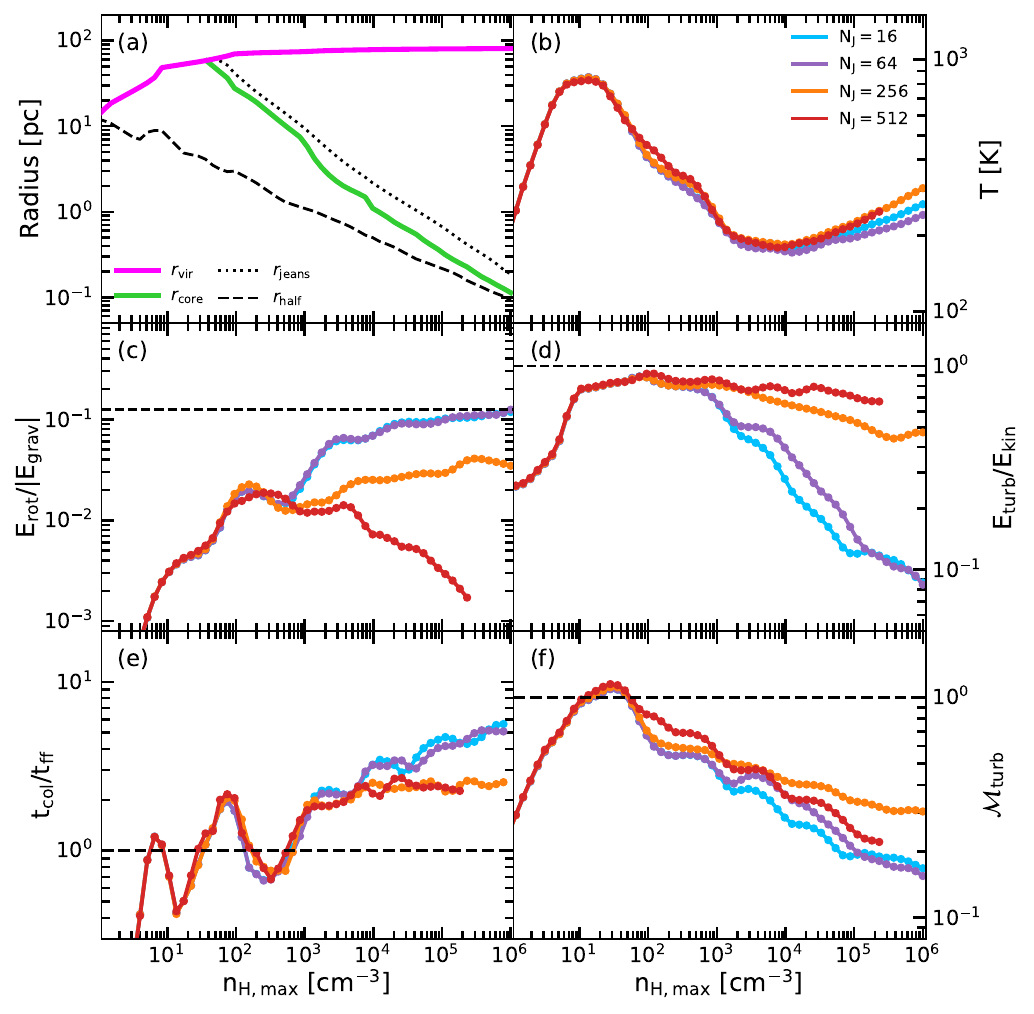}  
\caption{
Evolution of the central core in simulations with different Jeans resolutions, $N_{\rm J}=16$ (blue), $64$ (purple), $256$ (orange), and $512$ (red), as functions of the maximum number density $n_{\rm H,max}$. Panel (a) shows the characteristic radii in the $N_{\rm J}=16$ run: the virial radius $r_{\rm vir}$ (magenta), core radius $r_{\rm core}$ (green), Jeans radius $r_{\rm Jeans}$ (black dotted), and half-density radius $r_{\rm half}$ (black dashed). 
Panels (b)--(f) show, respectively, the central temperature $T$, the ratio of rotational to gravitational energy $E_{\rm rot}/|E_{\rm grav}|$, the turbulent kinetic energy fraction $E_{\rm turb}/E_{\rm kin}$, the collapse timescale normalized by the free-fall time $t_{\rm col}/t_{\rm ff}$, and the turbulent Mach number $\mathcal{M}_{\rm turb}$. These quantities are evaluated within the reference radius $r_{\rm ref}$, set to $r_{\rm vir}$ until $r_{\rm core}$ is defined and to $r_{\rm core}$ thereafter. The black dashed line in panel (c) indicates the upper limit for a collapsing cloud, $E_{\rm rot}/|E_{\rm grav}|=1/8$, corresponding to a rotational velocity equal to half the Keplerian velocity.
}
\label{fig3.8}
\end{figure*}
\begin{figure}
\centering
\includegraphics[trim=0 0 0 0, width=\linewidth, height=0.7\textheight, keepaspectratio, clip]{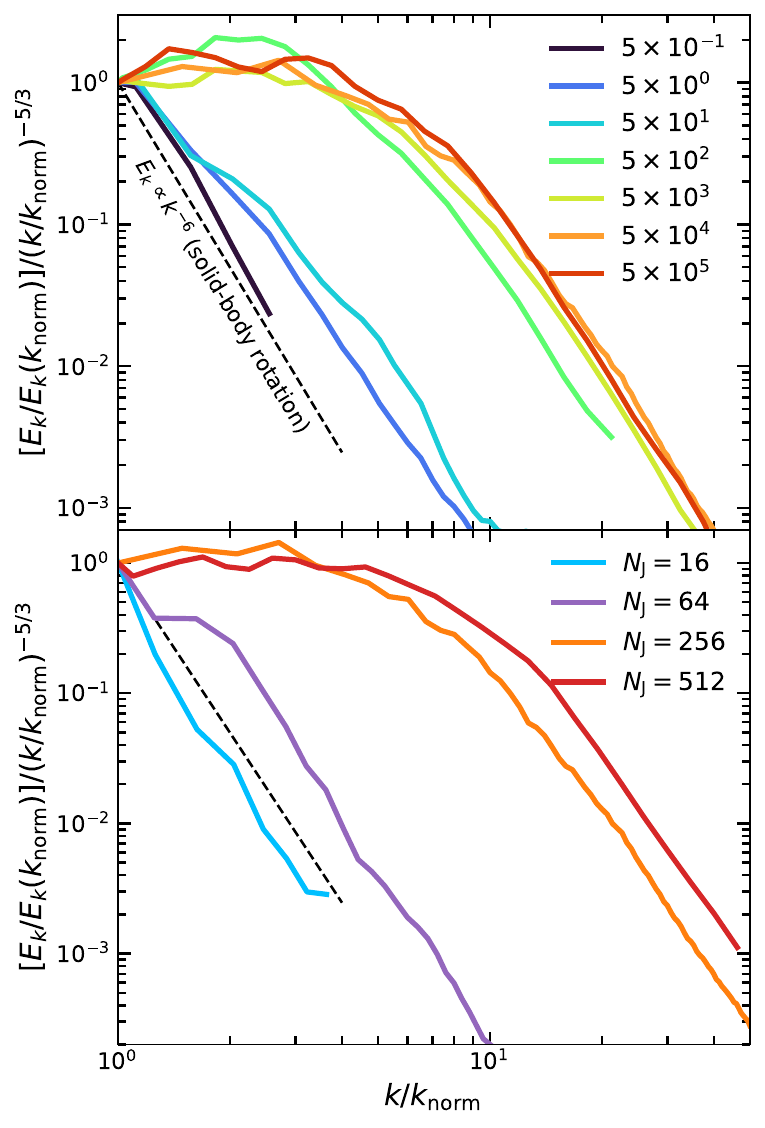}  
\caption{
Top: Evolution of the kinetic energy spectrum of the velocity field in the $N_{\rm J}=256$ run at different stages of the collapse, as indicated by the maximum number density $n_{\rm H,max}$.
Bottom: Kinetic-energy spectra at $n_{\rm H,max}=5\times10^{4}\ {\rm cm^{-3}}$ for runs with different Jeans resolutions, $N_{\rm J}=16,\ 64,\ 256,$ and $512$.
The spectrum $E_k$ is computed by Fourier transforming the velocity field after subtracting the collapse component. The wavenumber is normalized by $k_{\rm norm}=\pi/r_{\rm half}$. The vertical axis is normalized by the spectral energy at $k=k_{\rm norm}$ and by the Kolmogorov scaling, $E_k\propto k^{-5/3}$.
The black dashed line corresponds to an energy spectrum of $E_k\propto k^{-6}$, as expected for solid-body rotation with a Hann window applied.
}
\label{fig3.9}
\end{figure}
\begin{figure*}
\centering
\includegraphics[trim=350 250 0 180, width=\linewidth, height=0.75\textheight, keepaspectratio, clip]{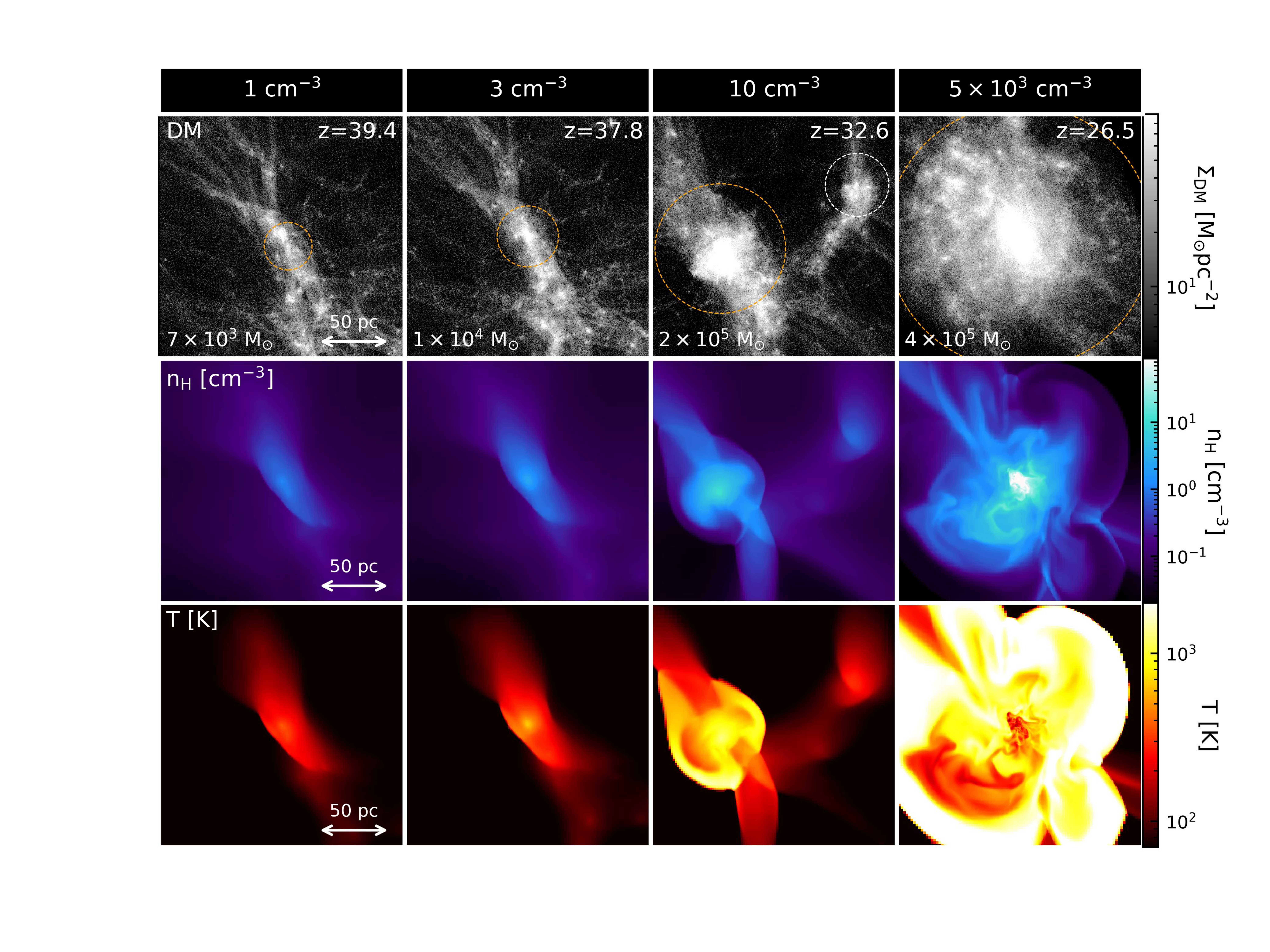}  
\caption{
Same as Fig.~\ref{fig3.1}, but for the strong-merger case in the $N_{\rm J}=256$ run.
The white circle in the DM panel indicates the virial radius of the subclump that perturbs the gas dynamics of the target minihalo (orange circle) through a merger.
}
\label{fig3.10}
\end{figure*}

The weaker rotation in higher-resolution runs can be explained by turbulent angular momentum transport.
The bottom row of Fig.~\ref{fig3.7} shows the enclosed-mass profiles of the specific angular momentum (black solid lines). To illustrate how the angular momentum direction varies with radius, we also plot its three components, $j_x$ (orange), $j_y$ (blue), and $j_z$ (green), in a coordinate system whose $z$-axis is aligned with the total angular momentum vector within $r_{\rm core}$ (vertical dash-dotted line). Dashed and solid lines indicate positive and negative values, respectively. The black dashed lines show the Keplerian specific angular momentum calculated from the enclosed gas and DM masses, i.e., $j_{\rm Kep}=\left[G(M_{\rm gas}+M_{\rm DM}) r \right]^{1/2}$.

In the lower-resolution runs, the angular momentum vectors remain well aligned throughout the central core. In contrast, their directions fluctuate with radius in the higher-resolution runs. These fluctuations arise from angular momentum redistribution by turbulence. Since the turbulent velocity exceeds the collapse velocity, turbulence can efficiently remove angular momentum from the central core and hence reduce its rotational support. A similar effect of turbulence was reported by \citet{Greif2012}.

Next, we compare the evolution of the inner core across different resolutions. Fig.~\ref{fig3.8} shows the evolution of (a) the characteristic radii, $r_{\rm vir}$ (magenta), $r_{\rm core}$ (green), and $r_{\rm Jeans}$ (dotted line), (b) the central temperature, (c) the rotational-to-gravitational energy ratio, $E_{\rm rot}/|E_{\rm grav}|$, (d) the turbulent-to-kinetic energy ratio, $E_{\rm turb}/E_{\rm kin}$ , (e) the ratio of the collapse timescale to the free-fall time, $t_{\rm col}/t_{\rm ff}$, and (f) the turbulent Mach number, $\mathcal{M}_{\rm turb}$, as functions of the maximum density, $n_{\rm H,max}$. The quantities in panels (b)--(f) are calculated by averaging or summing within 
the reference radius $r_{\rm ref}$, set to $r_{\rm vir}$ until $r_{\rm core}$ is defined and to $r_{\rm core}$ thereafter. For panel (c), we calculate $E_{\rm rot}$ about the rotation axis defined by the total angular momentum within $r_{\rm ref}$ and include contributions from both gas and DM in $E_{\rm grav}$. For panel (e), we define the collapse timescale as $t_{\rm col}\equiv\rho/\dot{\rho}$ and calculate $t_{\rm ff}$ using the mean density within $r_{\rm ref}$.

The core generally spins up when angular momentum transport is inefficient, leading to an increase in $E_{\rm rot}/|E_{\rm grav}|$. Indeed, in the lower-resolution runs ($N_{\rm J}\leq64$), where turbulence is not sufficiently developed, $E_{\rm rot}/|E_{\rm grav}|$ increases up to $\simeq0.125$ (black dashed line in Fig.~\ref{fig3.8}c), corresponding to $v_{\rm rot}\simeq v_{\rm Kep}/2$, the characteristic upper limit for a collapsing cloud. At higher resolutions, however, turbulent angular momentum transport becomes effective and suppresses the increase in $E_{\rm rot}/|E_{\rm grav}|$. As a result, turbulent motions become dominant over rotation in the higher-resolution runs ($N_{\rm J}\geq256$; Fig.~\ref{fig3.8}d).

These differences in the dynamical state affect the collapse rate and thermal evolution of the gas cloud. In the lower-resolution runs, the stronger rotational support deforms the cloud into a disk-like structure and slows its contraction, as evidenced by the slightly longer collapse timescale in Fig.~\ref{fig3.8}(e). The slower contraction, in turn, reduces compressional heating relative to radiative cooling, resulting in a slightly lower-temperature evolutionary track (Fig.~\ref{fig3.8}b). Note that including HD cooling, which is neglected in our simulations, could further enhance the differences in thermal evolution caused by the slower contraction and thereby affect the properties of the resulting first stars \citep[e.g.,][]{Hirano2014,Hirano2015,Lenoble2024}.

As shown in Fig.~\ref{fig3.8}(f), the turbulent Mach number gradually decreases to subsonic values after the onset of cooling-induced collapse ($n_{\rm H,max}\gtrsim 30\ {\rm cm^{-3}}$). The decline in $\mathcal{M}_{\rm turb}$ in the higher-resolution runs ($N_{\rm J}\geq 256$) can be understood in terms of the saturation level of turbulence. The saturation level of turbulence in a collapsing system is determined by the competition between turbulent dissipation and energy injection associated with gravitational contraction \citep[e.g.,][]{Robertson2012, Higashi2022}. From this balance, the saturation Mach number can be expressed in terms of the collapse timescale as $\mathcal{M}_{\rm turb,sat}\simeq 0.73(t_{\rm col}/t_{\rm ff})^{-1}$ for $\gamma_{\rm eff}=1.1$\footnote{This expression is derived from equation (14) of \citet{Higashi2022} using the relation $|H|=\dot{\rho}/(3\rho)=1/(3t_{\rm col})$. We adopt their fiducial values of the turbulent dissipation coefficient, $\eta=0.42$, and the turbulent driving scale relative to the Jeans length, $f_{\rm drive}=1/3$.}.
Since the collapse timescale in the higher-resolution runs is about $2$--$3$ times longer than the free-fall time (red and orange lines in Fig.~\ref{fig3.8}e), the saturation level is estimated to be $\mathcal{M}_{\rm turb,sat}\simeq 0.2$--$0.3$. Indeed, $\mathcal{M}_{\rm turb}$ in these runs appears to approach this level (Fig.~\ref{fig3.8}f). However, runaway collapse is expected to approach a self-similar solution with a collapse timescale shorter than the free-fall time, leading to a supersonic saturation level of turbulence, as shown by \citet{Higashi2022}. Such an evolution, in which turbulence passes through a subsonic phase before becoming supersonic, is seen in the cosmological simulations of \citet{Greif2012}.

Finally, we examine the kinetic energy spectra of the central region characterized by the half-density radius $r_{\rm half}$, defined as the radius at which the number density drops to half of $n_{\rm H,max}$ (the black dashed line in Fig.~\ref{fig3.8}a). We adopt $r_{\rm half}$ to focus on the nearly uniform-density region, allowing for a consistent comparison of the spectra at different evolutionary stages. To compute the spectra, we first extract a cubic region of side length $4r_{\rm half}$. We adopt this relatively large box size to better analyze the spectral shape around the wavenumber $k_{\rm norm}\equiv \pi/r_{\rm half}$. We then remap the velocity field from the multiple refinement levels onto a uniform grid. After subtracting the collapse component from the velocity field, we apply a Hann window function and perform the Fourier transform. For simplicity, we retain the rotational component.

We apply a Hann window function to reduce the effects of artificial discontinuities at the boundaries of the extracted region on the energy spectra. 
Without a window function, these discontinuities can produce an unphysical $k^{-2}$ spectrum, which is difficult to distinguish from Burgers ($k^{-2}$) or Kolmogorov ($k^{-5/3}$) turbulence spectra. In contrast, with a Hann window, the spectra can be much steeper than $k^{-2}$ when turbulence is not well developed.
For example, a velocity field consisting only of solid-body rotation yields an energy spectrum that asymptotically follows $E_k\propto k^{-6}$ at high wavenumbers, making it easier to distinguish rotational motions from turbulent motions.

The upper panel of Fig.~\ref{fig3.9} shows the evolution of the kinetic energy spectrum for the $N_{\rm J}=256$ run at the same evolutionary stages as in Fig.~\ref{fig3.3}. The horizontal axis is the wavenumber normalized by $k_{\rm norm}$, while the vertical axis is the spectral energy normalized by its value at $k_{\rm norm}$ and by the Kolmogorov scaling, $E_k\propto k^{-5/3}$. The black dashed line corresponds to an energy spectrum of $E_k\propto k^{-6}$, as expected for solid-body rotation with a Hann window applied. As seen in the figure, before the onset of cooling-induced runaway collapse ($n_{\rm H,max}<50\ {\rm cm^{-3}}$), the spectra roughly follow the rigid-rotation slope (black dashed line), indicating that small-scale turbulent fluctuations have not yet developed. Once the cloud enters runaway collapse, the power on small scales rapidly increases, forming an inertial range that roughly follows the Kolmogorov scaling, $E_k\propto k^{-5/3}$. The spectra begin to fall below the Kolmogorov scaling at $k/k_{\rm norm}\gtrsim 4$. This suppression of small-scale power is likely caused by numerical dissipation, as commonly seen in numerical simulations \citep[e.g.,][]{Kitsionas2009}.

In the lower panel of Fig.~\ref{fig3.9}, we compare the kinetic energy spectra at $n_{\rm H,max}=5\times10^{4}\ {\rm cm^{-3}}$ for four different numerical resolutions. In the lower-resolution runs ($N_{\rm J}\leq64$), which are dominated by rotation (Fig.~\ref{fig3.8}c), we see no clear evidence of the development of small-scale turbulence. In contrast, the higher-resolution runs ($N_{\rm J}\geq256$) exhibit a turbulent inertial range that roughly follows the Kolmogorov scaling. 
\subsection{Merger effects on gas cloud core}\label{sec3.3}
\begin{figure}
\centering
\includegraphics[trim=9 7 10 9, width=\linewidth, height=0.7\textheight, keepaspectratio, clip]{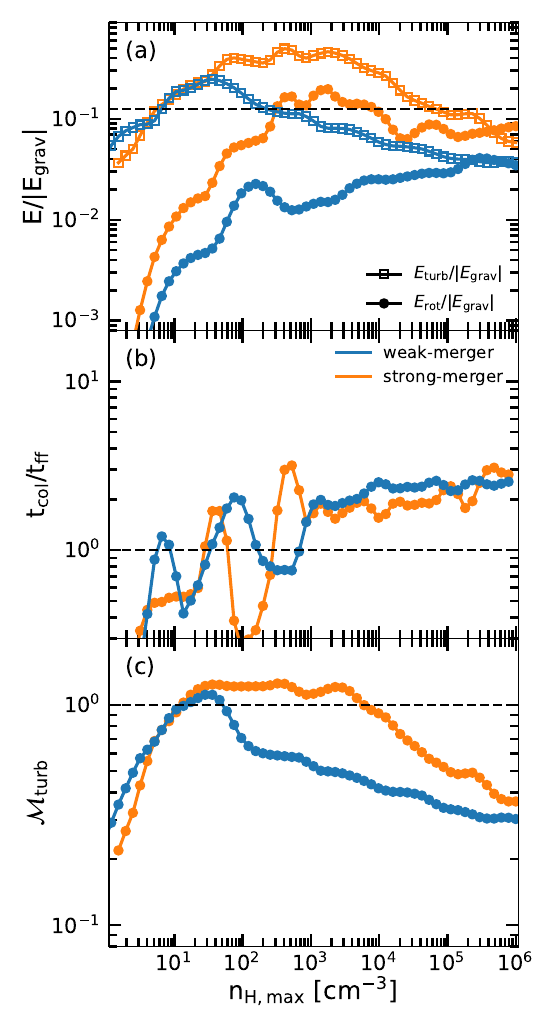}  
\caption{
Same as Fig.~\ref{fig3.8}, but showing the evolution of (a) the energy ratios $E_{\rm rot}/|E_{\rm grav}|$ (lines with circles) and $E_{\rm turb}/|E_{\rm grav}|$ (lines with squares), (b) the collapse timescale normalized by the free-fall time $t_{\rm col}/t_{\rm ff}$, and (c) the turbulent Mach number $\mathcal{M}_{\rm turb}$, for the weak-merger (blue) and strong-merger (orange) minihalos.
}
\label{fig3.12}
\end{figure}
In Sects.~\ref{sec3.1} and \ref{sec3.2}, we show, based on a single minihalo sample, that the gas cloud core is dominated by turbulent motions. In general, however, the properties of gas cloud cores are expected to depend on the characteristics of their host minihalos. Therefore, a statistical study of multiple minihalos is ultimately required to establish the general properties of turbulence in gas cloud cores. As a first step toward such a statistical investigation, we compare the weak-merger minihalo (Sect.~\ref{sec3.1}) with a strong-merger minihalo. The latter represents a contrasting case in which mergers with DM subclumps strongly perturb the dynamics of the gas cloud.

Fig.~\ref{fig3.10} is presented in the same format as Fig.~\ref{fig3.1}, but for the strong-merger minihalo with a resolution of $N_{\rm J}=256$. As in the weak-merger case, the strong-merger minihalo grows through the continuous assembly of DM and accretion of gas. However, the strong-merger minihalo experiences a merger with a relatively massive DM subclump, whose mass is about $10\ \%$ of the minihalo mass, as indicated by the white circle in the third column. This subclump collides with the minihalo at $n_{\rm H,max}\sim10^{2}\ {\rm cm^{-3}}$ and injects a substantial amount of kinetic energy into the gas cloud. As a result, the density structure and dynamics of the central gas cloud are strongly disturbed, as seen in the panels in the rightmost column.

To examine the impact of the merger on the dynamics of the inner core, we compare the weak-merger and strong-merger minihalos in Fig.~\ref{fig3.12}, as in Fig.~\ref{fig3.8}. The panels show the evolution of (a) $E_{\rm rot}/|E_{\rm grav}|$ (lines with circles) and $E_{\rm turb}/|E_{\rm grav}|$(lines with squares), (b) $t_{\rm col}/t_{\rm ff}$, and (c) the turbulent Mach number $\mathcal{M}_{\rm turb}$ as functions of the maximum density $n_{\rm H,max}$. The blue and orange lines represent the weak-merger and strong-merger minihalos, respectively.

The timing of the collision of the DM subclump with the inner core can be identified from the behavior of the collapse timescale $t_{\rm col}$ shown in Fig.~\ref{fig3.12}(b). The gas carried by the DM subclump rapidly compresses the inner core, resulting in a sharp decrease in $t_{\rm col}/t_{\rm ff}$ at $n_{\rm H,max}\simeq10^{2}\ {\rm cm^{-3}}$. As shown in Fig.~\ref{fig3.12}(a), the merger causes the rotational strength $E_{\rm rot}/|E_{\rm grav}|$ (orange line with circles) to exceed the expected upper limit of $1/8$ during runaway collapse (black dashed line). The turbulent motions are also enhanced by the kinetic energy injected by the merger, pushing $E_{\rm turb}/|E_{\rm grav}|$ up to $\sim0.5$ (orange line with squares). Consequently, the turbulent motions remain transonic ($\mathcal{M}_{\rm turb}\sim1$) over a wider density range than in the weak-merger case (Fig.~\ref{fig3.12}c).

However, both $E_{\rm rot}/|E_{\rm grav}|$ and $E_{\rm turb}/|E_{\rm grav}|$ gradually decrease after their enhancement by the merger. The decrease in $E_{\rm rot}/|E_{\rm grav}|$ is mainly attributed to angular momentum transport by the enhanced turbulence. Meanwhile, the contraction timescale settles at $t_{\rm col}/t_{\rm ff}\sim2$--$3$, resulting in a subsonic saturation level of $\mathcal{M}_{\rm turb}\sim0.2$--$0.3$. Consequently, by the time $n_{\rm H,max}$ reaches $\sim10^{6}\ {\rm cm^{-3}}$, the inner core in the strong-merger case approaches a dynamical state similar to that in the weak-merger case (Fig.~\ref{fig3.12}c). 
These results suggest that angular momentum transport and turbulent saturation drive the inner core toward a similar dynamical state regardless of the assembly history of the minihalo.
\section{Summary and discussion}\label{secSum}
We have performed high-resolution cosmological zoom-in simulations of minihalos to investigate the dynamical evolution of first-star-forming clouds during runaway collapse. In particular, we have focused on the development of turbulence and its dependence on numerical resolution. Our findings are summarized as follows:
\begin{itemize}
\item 
Turbulence within the gas cloud naturally arises from gas accretion and develops rapidly around the onset of runaway collapse, with the turbulent energy exceeding the rotational energy.

\item 
In turbulence-dominated clouds, angular momentum transport by turbulence prevents the inner core from spinning up during collapse. As a result, the inner core maintains a nearly spherical shape and continues to collapse without being significantly slowed or deformed into a disk-like structure by centrifugal support.
\item 
Turbulent angular momentum transport is observed in simulations with $N_{\rm J}\geq256$, which is also the minimum resolution needed to capture the turbulent inertial range inside the inner core.
\item 
Mergers of DM subclumps have the potential to enhance both turbulent and rotational energies by injecting additional kinetic energy into the gas cloud. However, the enhanced rotational motion eventually weakens through turbulent angular momentum transport during runaway collapse. The turbulence also decays toward its subsonic saturation level of $\mathcal{M}_{\rm turb}\simeq0.2$--$0.3$. Consequently, regardless of the assembly history of the minihalo, the collapsing core naturally passes through a phase of subsonic turbulence without dynamically significant rotation.
\end{itemize}
One limitation of our simulations is that HD cooling is not included. Previous studies have shown that when cloud collapse is delayed, for example by rotational support, HD cooling can become effective and reduce the gas temperature to several tens of kelvin \citep[e.g.,][]{Hirano2014,Hirano2015, Lenoble2024}. First stars forming from such strongly cooled clouds are expected to have a systematically lower characteristic mass. Our results therefore suggest that turbulence may suppress this low-temperature pathway by transporting angular momentum outward and preventing rotational support from delaying contraction. In this sense, turbulence may have the effect of reducing the likelihood of forming low-mass first stars.

Turbulent angular-momentum transport may also affect the properties of binary systems. Since turbulence efficiently removes angular momentum from the central core during the runaway-collapse phase, the gas subsequently accreted onto the protostellar system is expected to have lower specific angular momentum. This may help suppress the expansion of binary orbits caused by the accretion of high-angular-momentum gas \citep[e.g.,][]{Sugimura2023} and thereby favor the formation of binaries with smaller separations.

Turbulence is also expected to play a key role in the magnetization of first-star-forming clouds. Magnetization begins with the generation of seed magnetic fields through the Biermann battery mechanism \citep{Biermann1950,Biermann1951}, which can operate at accretion shocks. Since the magnetic induction and gas vorticity equations have the same form when the dissipation terms are negligible, the magnetic field and vorticity evolve in parallel \citep{Kulsrud1997}. If both are initially zero, their magnitudes are related by $B\simeq 1.2\times10^{-4}\omega\ {\rm G}$, where $\omega$ is the magnitude of vorticity and the ionization fraction is assumed to be negligible.\footnote{This relation generally breaks down when dissipation becomes important, namely, when the turbulent cascade reaches the viscous scale or the numerical dissipation scale in simulations.} Using this relation, we estimate the magnetic field strength at $n_{\rm H,max}\simeq 10\ {\rm cm}^{-3}$, just before the onset of cooling-induced collapse, to be $\langle B\rangle\sim 10^{-18}\ {\rm G}$ from the volume-averaged vorticity within the virial radius, $\langle\omega\rangle\sim 10^{-14}\ {\rm s}^{-1}$. This estimate is of the same order of magnitude as those based on the virial quantities of minihalos in previous studies \citep[e.g.,][]{Kulsrud2005,McKee2020}. In general, turbulent vorticity is sensitive to numerical resolution owing to the substantial contribution from small scales. However, at this stage, the mean vorticity magnitude (and thus the estimated field strength) depends only weakly on resolution. We confirmed that coarsening the velocity field by a factor of two only slightly changes the mean vorticity magnitude, owing to the steep decline of the velocity spectrum at scales well above the numerical dissipation scale (see the upper panel of Fig.~\ref{fig3.9}).

Once runaway collapse begins, turbulence cascades toward smaller scales and drives the small-scale dynamo, leading to exponential growth of magnetic fields. The magnetic energy can eventually reach equipartition with the turbulent kinetic energy \citep[e.g.,][]{Schleicher2010,Schober2012}, and such strong magnetic fields have the potential to affect the nature of the first stars \citep[e.g.,][]{Sharda2020, Stacy2022, Sadanari2024}. Since our simulations suggest that turbulence naturally develops regardless of the assembly history of the minihalo, dynamically significant magnetic fields may be common in first-star-forming environments. The impact of magnetic fields on star formation depends on when they reach equipartition during collapse. This will be investigated in future cosmological MHD simulations including the Biermann battery term.

\begin{acknowledgements}
We thank Drs. Shingo Hirano, Sho Higashi, Sunmyon Chon, Beno\^it Commer\c{c}on, and Joakim Rosdahl for fruitful discussions and useful comments. KES is supported by the JSPS Overseas Research Fellowships and JSPS KAKENHI Grant Number JP25K23390. KS is supported by MEXT/JSPS KAKENHI Grant Numbers JP22KK0043, JP24H00002, JP26H02060, JP26K00731, JP26K00743, and JP26K22345, and by the MEXT Supporting Pioneering Research through AI for 1,000 Discovery challenges Program (SPReAD) Japan Grant Number JPMXP1726257764. The numerical simulations were carried out on the HPE Cray XD2000 at the Center for Computational Astrophysics (CfCA), National Astronomical Observatory of Japan, and at the Yukawa Institute Computer Facility, Kyoto University.
\end{acknowledgements}


\bibliographystyle{aa}
\bibliography{hoge_cosmo}
\end{document}